\documentclass[sigconf]{acmart}

\usepackage{booktabs}
\usepackage{tabularx}

\newcommand{\sys}{Boring~Killer}
\newcommand{\regime}[1]{\texttt{#1}}

\AtBeginDocument{%
  }

\copyrightyear{2026}
\acmYear{2026}
\setcopyright{cc}
\setcctype{by-nc-nd}
\acmConference[UbiComp Companion '26]{Companion of the 2026 ACM International Joint Conference on Pervasive and Ubiquitous Computing}{October 11--15, 2026}{Shanghai, China}
\acmBooktitle{Companion of the 2026 ACM International Joint Conference on Pervasive and Ubiquitous Computing (UbiComp Companion '26), October 11--15, 2026, Shanghai, China}
\acmDOI{10.1145/3798063.3839159}
\acmISBN{979-8-4007-2533-3/2026/10}

\begin{document}

\title{Boring Killer: Staged Defamiliarization for Camera-Mediated Everyday XR Narration}

\author{Qing Zhang}
\orcid{0000-0002-0622-932X}
\affiliation{%
  \institution{The University of Tokyo}
  \city{Tokyo}
  \country{Japan}}
  \email{qzkiyoshi@gmail.com}

\author{Chenrui Ma}
\orcid{0009-0002-9768-1369}
\affiliation{%
  \institution{The University of Tokyo}
  \city{Tokyo}
  \country{Japan}}
  \email{machenrui233@gmail.com}

\author{Jing Huang}
\orcid{0000-0003-3128-2912}
\affiliation{%
  \institution{Tokyo University of the Arts}
  \city{Tokyo}
  \country{Japan}}
    \email{hkoukenj@gmail.com}

\author{Jun Rekimoto}
\orcid{0000-0002-3629-2514}
\affiliation{%
\institution{Sony Computer Science Laboratories}
  \city{Kyoto}
  \country{Japan}}
\email{rekimoto@acm.org}

\author{Yoshio Ishiguro}
\orcid{0000-0002-1781-6212}
\affiliation{%
  \institution{The University of Tokyo}
  \city{Tokyo}
  \country{Japan}}
\email{ishiy@acm.org}
\renewcommand{\shortauthors}{Qing Zhang, Chenrui Ma, Jing Huang, Jun Rekimoto, and Yoshio Ishiguro}

\begin{abstract}
Everyday camera streams are visually active but can be narratively repetitive: corridors, desks, caf\'es, commutes, and repeated activities may change at the pixel level while offering little new experiential material. We study staged defamiliarization as a mechanism intended for this narrative-monotony problem in camera-mediated everyday XR, while evaluating a narrower textual-output question. \sys{} is a prototype that samples egocentric video and turns each tick into a magic-realist micro-narrative sentence. We compare a flat prompting baseline, \regime{A\_flat}, with a complete staged-defamiliarization regime, \regime{D\_full}, which shares the same tick-1 motif and narrator-voice anchoring, rolling summary, recent-sentence memory, and editorial pass, but adds a three-phase pacing arc and a rotating four-lens defamiliarization schedule. Across eight short egocentric clips and six vision-language backends, \regime{D\_full} improves the two-judge mean Faris magical-realism composite for five of six backends in paired complete-case analysis, with Spearman inter-judge agreement $\rho=0.44$ on the endpoint corpus. We treat this endpoint comparison as an initial test of a mechanism intended for narrative monotony, not as a direct evaluation of perceived monotony or boredom; direct wearable deployment and human-experience validation remain future work.
\end{abstract}



\begin{teaserfigure}
  \includegraphics[width=\textwidth]{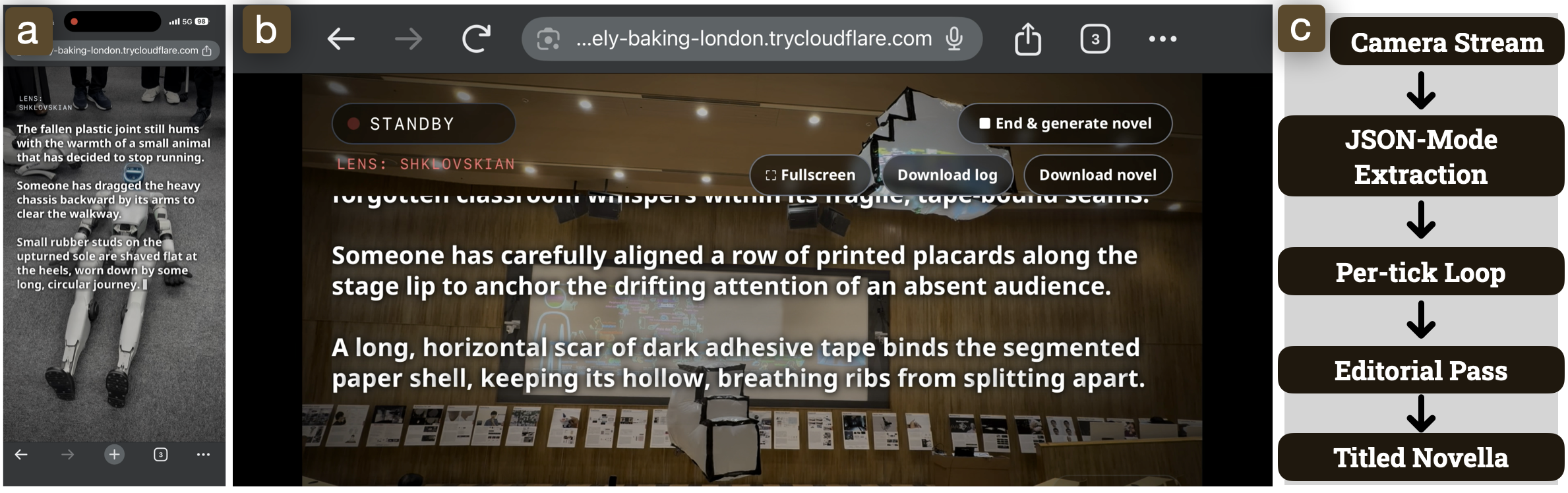}
  \caption{Boring Killer narrates a wearer's camera feed as a magic-realist micro-novella. (a, b) Example interface views show Shklovskian narration over two everyday scenes: a fallen humanoid limb and a paper-sculpture installation. (c) The \regime{D\_full} pipeline turns a camera stream into a session-level anchor, per-tick narrative sentences, and a final editorial pass that produces a titled novella.}
  \Description{Composite teaser showing two camera-conditioned storytelling examples and a simplified D_full pipeline from camera stream to JSON-mode extraction, per-tick loop, editorial pass, and titled novella.}
  \label{fig:teaser}
\end{teaserfigure}

\maketitle

\section{Introduction}

Everyday XR increasingly treats ordinary surroundings as computational material. A camera-mediated system can recognize a cup, a hallway, a countertop, or a commuter platform and respond in the moment. Yet visual availability is not the same as interactional meaningfulness. Everyday egocentric streams contain constant pixel-level motion: gait shifts the camera, hands enter and leave frame, lighting changes, and nearby objects move slightly. At the same time, the experience can remain semantically repetitive. The wearer may sit at the same desk, walk the same corridor, wait in the same caf\'e, or perform the same household task for several minutes. For an ambient narrator, this creates a narrow but important design problem: how can the system sustain interpretive variation when the environment supplies little new narrative material?

We call this the narrative-monotony problem. It differs from simple visual stagnation. A stream need not freeze to become narratively thin; it can change continuously while remaining experientially familiar. This distinction matters for everyday XR because many plausible camera-conditioned applications are not organized around spectacular events. They are organized around ordinary places and repeated routines. If an ambient storytelling system merely describes each frame, it may either repeat itself or escalate into unsupported invention. The interaction challenge is therefore to vary interpretation without pretending that the scene itself has changed more than it has.

We explore this question through \sys, an ambient storytelling prototype for everyday XR. \sys{} samples egocentric video frames and generates a sequence of magic-realist sentences. Rather than treating each frame as an independent captioning problem, the system uses staged defamiliarization: it changes the interpretive lens over time. An initial frame establishes a hidden motif and narrator voice card; later ticks rotate through several literary lenses while maintaining a rolling summary and recent-sentence memory. The design is informed by computational animism, in the limited sense that ordinary objects and environments are prompted as if they can carry agency, memory, or atmosphere. Figure~\ref{fig:teaser} shows two interface examples and a simplified overview of the pipeline. In this workshop paper, we use computational animism as a design rationale rather than as a general theory.

Our empirical question is: Does \regime{D\_full} improve judged magical-realism quality over \regime{A\_flat} on short everyday egocentric streams? From a broader design space, this paper focuses only on the endpoint comparison between \regime{A\_flat}, a flat prompting baseline, and \regime{D\_full}, the complete staged-defamiliarization regime. We evaluate this comparison across eight short egocentric clips and six vision-language backends. The evidence is textual-output quality judged by two frontier-model judges using Faris's five-attribute magical-realism composite. We therefore treat this endpoint comparison as an initial test of a mechanism intended for narrative monotony, rather than a direct evaluation of perceived monotony. It is not a user study, and it does not evaluate attention, engagement, boredom, comfort, or behavior in a wearable deployment.

This scope is intentional. EverydayXR raises questions about always-available perception, device constraints, privacy, social acceptability, and long-term use. The present paper addresses only one prerequisite: whether a temporal prompting regime can improve judged literary qualities of generated narration on everyday egocentric streams. It does not show that the selected clips are monotonous, that output repetition decreases, or that readers perceive less boredom. Direct AR-glasses deployment, in-the-wild evaluation, monotony-specific metrics, and human-experience validation remain future work.

We make two bounded contributions:
\begin{enumerate}
\item A camera-conditioned storytelling prototype motivated by narrative monotony in repeated everyday scenes.
\item A focused computational characterization comparing the complete staged-defamiliarization regime, \regime{D\_full}, with a flat prompting baseline, \regime{A\_flat}, across six vision-language backends under a bundled manipulation of pacing and rotating lenses.
\end{enumerate}

\section{Related Work and Design Rationale}

\textbf{Camera-mediated everyday interaction.} Prior mobile and wearable AR systems show how cameras can attach computation to everyday surroundings. NaviCam used a palmtop video see-through display and visual ID tags to connect information with physical objects \citep{rekimoto1997navicam}. More recent AR-language systems use situated perception to support contextual vocabulary learning and conversation practice \citep{schorr2024foreign,lee2024earll,bendarkawi2025conversar}. AR storytelling work has also grounded stories in physical scenes, though often through fixed scripts, virtual characters, or explicit authoring pipelines \citep{li2022arstorytelling,lee2025imaginate}. Closest in spirit, Talking Spell gives everyday objects anthropomorphic voices through wearable perception \citep{wang2025talkingspell}. \sys{} inherits this camera-as-interpretive-lens stance but shifts the output toward continuous literary narration.

\textbf{Defamiliarization and animistic narration.} Defamiliarization names the artistic strategy of making the familiar strange, classically associated with Shklovsky's \emph{ostranenie} \citep{shklovsky1917art}. Magical realism similarly lets ordinary worlds coexist with irreducible or unsettling elements; Faris's five attributes provide the rubric used in our evaluation \citep{faris2004ordinary}. Anthropological and design accounts of animism motivate treating objects and environments as relational and agentive without claiming that the system discovers actual agency \citep{descola2013beyond,ingold2000perception,marenko2014neoanimism}. In \sys, these traditions are operationalized as prompt lenses for ordinary camera frames.

\textbf{Temporal coherence in generation.}
Human writing-process models distinguish planning, translating, and reviewing as interacting stages of composition \citep{hayes1980}. Recent long-form generation systems use mechanisms such as outlining, planning, memory, and revision to support coherence over extended text \citep{xia2025storywriter,wang2024dome}. LongGenBench separately evaluates the broader challenge of sustained long-form generation \citep{wu2025longgenbench}. \sys{} uses a lighter structure appropriate to a camera stream: per-tick generation with recent context and a rolling summary, followed by an editorial pass. The design question is not how to produce a long story from a fixed premise, but how to keep narration coherent and varied as mundane visual input arrives over time.

\section{Boring Killer}
\label{sec:system}

\begin{figure*}[t]
  \centering
  \includegraphics[width=\textwidth]{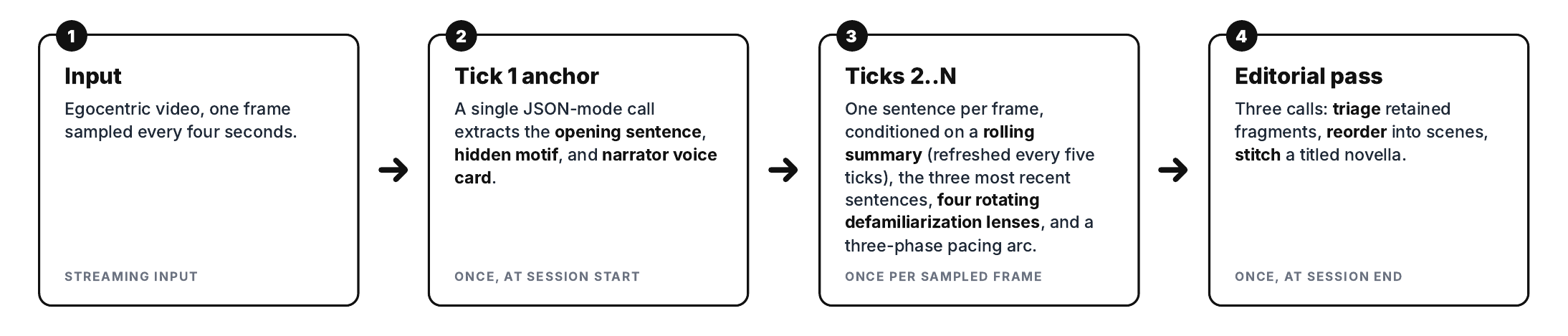}
  \caption{\sys{}'s \regime{D\_full} pipeline. Tick 1 anchors the session
  with an opening sentence, hidden motif, and narrator voice card. Later
  ticks generate one sentence per sampled frame using rolling summary,
  recent-sentence memory, four rotating defamiliarization lenses, and
  three-phase pacing; a triage--reorder--stitch pass composes the final
  novella. The two temporal controls manipulated between conditions are
  the rotating lenses and the pacing arc in stage 3; all other stages are
  shared between \regime{A\_flat} and \regime{D\_full}.}
  \Description{Pipeline figure showing the Boring Killer D_full process: frame sampling, Tick 1 motif and voice extraction, per-tick generation with rolling memory and rotating lenses, and final triage, reorder, and stitch editing.}
  \label{fig:workshop_pipeline}
\end{figure*}

Figure~\ref{fig:workshop_pipeline} summarizes the evaluated pipeline. \sys{} takes an egocentric camera stream as input and produces a sequence of short narrative fragments. In the evaluated prototype, each session samples one frame every four seconds. This cadence is meant to approximate an ambient narrator that periodically reacts to a wearer's surroundings, not a frame-by-frame video captioner. The system is situated within camera-mediated everyday XR, but the present evaluation uses prerecorded egocentric video clips and model execution on a workstation testbed rather than direct AR-glasses deployment. The evaluated prototype presents each generated sentence as text overlaid on the live camera view in a browser-based interface, running either on a smartphone held in the hand or on a laptop connected to a webcam. Integration into a head-worn display, an audio-narration channel, or a wearable-glasses form factor remains future work.

The complete regime, \regime{D\_full}, begins with a special first tick. Tick 1 makes a single JSON-mode call that extracts three elements from the first sampled frame: an opening sentence, a hidden motif, and a narrator voice card. The hidden motif is a short phrase that captures an emotional or thematic subtext for the session. The narrator voice card specifies a compact narrative persona. These elements serve as anchors so that later sentences need not rediscover the session's tone from scratch.

For ticks 2 through $N$, the system generates one sentence per sampled frame. Each prompt includes the constant theme statement, the hidden motif and narrator voice card, a rolling summary, the three most recent generated sentences, and a tick-specific mode block. The rolling summary is refreshed every five ticks, giving the model compressed session memory without requiring the full transcript in every call. The recent-sentence memory supports local continuity, while the summary supports broader coherence.

Both endpoint conditions used identical frame inputs, tick-1 motif and narrator-voice extraction, the same rolling-summary refresh cadence, the same last-three-sentence local memory, the same per-backend generation settings, and the same three-stage editorial pass. They differed only in the two manipulated temporal controls: \regime{A\_flat} used neither the three-phase pacing arc nor the rotating defamiliarization lenses, whereas \regime{D\_full} used both. The comparison therefore isolates the effect of these two temporal controls acting as a bundle rather than the effect of any single component in the pipeline. Throughout this paper we use ``staged defamiliarization'' to refer to that two-control bundle; isolating the individual contribution of the pacing arc from the rotating lenses is deferred to a full-paper $2\times2$ analysis.

The distinctive part of \regime{D\_full} is its staged defamiliarization schedule. Per-tick prompts rotate through four lenses: past-action inference, estrangement, personification, and atmosphere. The system therefore changes the narrative task even when the visual scene remains similar. A desk may first be treated as evidence of prior action, then as an unfamiliar object, then as a thing with quasi-agency, and then as part of an atmospheric field. This rotation is deterministic, creating a reproducible mapping from tick number to mode.

\regime{D\_full} also uses three pacing phases. Early ticks establish the scene and voice; middle ticks deepen tension and implication; later ticks gather motifs and move toward closure. The pacing arc is not a plot outline. It is a lightweight temporal control that biases how each sentence functions within the session.

After per-tick generation, \sys{} runs a three-call editorial pass. The triage call identifies the strongest fragments and weak candidates for cutting. The reorder call groups retained fragments into a small number of thematic scenes and orders them for flow. The stitch call writes a titled novella with a brief opening, lightly bridged fragments, and a short coda returning to the motif. This editorial pass is included in both endpoint configurations so that the comparison focuses on the prompting regime rather than on whether outputs are edited at all.

The comparison condition, \regime{A\_flat}, preserves the same general camera-conditioned generation setting but removes the two staged temporal controls. It does not use the three-phase pacing arc or rotating defamiliarization modes. The present paper focuses on \regime{A\_flat} and \regime{D\_full} as endpoint configurations from a larger design space. Intermediate conditions (\regime{B\_pacing}: pacing only; \regime{C\_animism}: lenses only) are intentionally reserved for a later full paper.

\section{Focused Evaluation}
\label{sec:evaluation}

We evaluated whether \regime{D\_full} improves judged magical-realist narrative quality relative to \regime{A\_flat}. The corpus contains eight source clips ranging from 68 to 336 seconds in length; four come from Project Aria Everyday Activities \citep{lv2024ariaeveryday} and four are author-recorded everyday clips (cooking, eating, walking outdoors, sitting in a sunroom). For a controlled comparison across clips of varying length, each session used the first 12 sampled frames at four-second intervals, covering a 48-second window beginning with the first frame (timestamps 0--44 seconds). Each session therefore comprised 12 ticks: a tick-1 JSON-mode call that produced the opening sentence, hidden motif, and narrator voice card, followed by 11 per-frame sentence generations at ticks 2--12, yielding 12 sentences per session before the editorial pass.

The six backends span cloud-hosted API models and local or edge-oriented models: Gemini 3 Flash Preview, Claude Sonnet 4.6, GPT-5.4-mini, Qwen3.6-35B-A3B, Gemma 4 31B, and Gemma 4 E4B. Local backends were served through Ollama on a dual-A6000 workstation \citep{ollama2026}. We retain the backend names used in the source evaluation and do not treat the set as a complete taxonomy of model capability.

Each final novella was judged independently by two frontier models. Judges were Claude Opus 4.7 (Anthropic Messages API, model id \texttt{claude-opus-4-7}) and Gemini 3.1 Pro Preview (Google Generative Language API v1beta, model id \texttt{gemini-3.1-pro-preview}); both were queried in May 2026. Each novella was scored in a single stateless API call using an identical Faris-rubric prompt; the prompt contains the novella text only, with no backend, regime, or clip metadata, so judges were blind to condition. Gemini Pro used $\mathrm{temperature}=0.3$, $\mathrm{topP}=0.9$, and dynamic-thinking mode ($\mathrm{thinkingBudget}=-1$; Gemini~Pro rejects a thinking budget of zero); Claude Opus~4.7 was queried at default sampling because this model deprecates the \texttt{temperature} parameter. Responses were parsed against a JSON schema containing five 1--5 Faris attribute scores, a 1--5 would-keep-reading rating, and a 2--3 sentence justification; malformed responses would have been logged and excluded, but no such failures occurred on the 93 endpoint novellas. Calls were stateless, with no cross-item context carried between evaluations. The primary metric is a Faris-composite magical-realism score: the mean of five 1--5 attributes covering the irreducible element, phenomenal world, unsettling doubts, merging realms, and disruption of received ideas \citep{faris2004ordinary}. We use LLM-as-judge because prior work has used prompted frontier models for scalable quality and preference judgments \citep{zheng2023judging,liu2023geval}, but we treat the scores as proxies for textual-output quality rather than as reader experience. Spearman inter-judge agreement on the Faris composite, computed on the 93 endpoint novellas analyzed here, is $\rho=0.44$; on the would-keep-reading rating it is $\rho=0.57$.

Of the 96 attempted endpoint sessions (6 backends $\times$ 2 regimes $\times$ 8 clips), 93 produced a final novella after the editorial pass; three failures---two \regime{A\_flat} and one \regime{D\_full}---occurred on Claude Sonnet~4.6 due to editorial-pass JSON validation errors. All statistics reported below use paired complete cases per backend: for Claude, this restricts the comparison to the five clips for which both endpoint outputs succeeded; for the other five backends, every clip yielded outputs in both conditions.

\begin{table}[t]
  \centering
  \caption{Endpoint comparison, paired complete-case per backend. Scores are two-judge mean Faris composite (1--5); $\Delta$ is \regime{D\_full}$-$\regime{A\_flat}. CIs are bootstrap 95\% intervals over paired clips.}
  \label{tab:endpoint}
  % \scriptsize
  \setlength{\tabcolsep}{2.5pt}
  \begin{tabular}{@{}lrrrr@{}}
    \toprule
    Backend & $n$ & \regime{A\_flat} & \regime{D\_full} & $\Delta$ [95\% CI] \\
    \midrule
    Claude Sonnet 4.6 & 5 & 3.92 & 4.22 & $+0.30$ [$0.00$, $+0.60$] \\
    Gemini 3 Flash & 8 & 3.66 & 4.03 & $+0.36$ [$+0.13$, $+0.60$] \\
    Qwen3.6-35B-A3B & 8 & 3.48 & 3.75 & $+0.28$ [$+0.11$, $+0.46$] \\
    GPT-5.4-mini & 8 & 3.63 & 3.85 & $+0.23$ [$+0.04$, $+0.40$] \\
    Gemma 4 31B & 8 & 3.51 & 3.74 & $+0.23$ [$+0.10$, $+0.34$] \\
    Gemma 4 E4B & 8 & 3.20 & 3.16 & $-0.04$ [$-0.25$, $+0.24$] \\
    \bottomrule
  \end{tabular}
  \Description{Single-column table comparing A_flat and D_full Faris composite scores for six backends, including paired deltas and bootstrap confidence intervals.}
\end{table}

Table~\ref{tab:endpoint} reports the central result for the paper's bounded empirical question. \regime{D\_full} improves the two-judge mean Faris composite for five of six backends in paired complete-case analysis. The per-clip paired gains are $+0.36$ for Gemini~3 Flash Preview, $+0.30$ for Claude Sonnet~4.6 ($n=5$), $+0.28$ for Qwen3.6-35B-A3B, $+0.23$ for GPT-5.4-mini, and $+0.23$ for Gemma~4 31B. Gemma~4 E4B is the exception, with a paired difference of $-0.04$. Across the five improving backends, the magnitude is modest but consistent: the full regime changes judged quality by roughly a quarter to a third of a point on a 5-point composite scale, with bootstrap 95\% confidence intervals excluding zero for four of the five (Gemini, Qwen, GPT, Gemma~31B); the Claude CI barely touches zero, reflecting the small $n=5$ from missing outputs, and the Gemma~4 E4B CI straddles zero.

Table~\ref{tab:excerpts} provides three illustrative \regime{D\_full} excerpts spanning backend capability levels. They show output texture but are not controlled comparisons between regimes.

\begin{table*}[t]
  \centering
  \caption{Illustrative \regime{D\_full} excerpts spanning backend capability levels. They show output texture, not a causal regime effect; parentheses report each novella's two-judge mean Faris composite.}
  \label{tab:excerpts}
  \footnotesize
  \setlength{\tabcolsep}{5pt}
  \renewcommand{\arraystretch}{1.08}
  \begin{tabularx}{\textwidth}{@{}p{0.18\textwidth}X p{0.24\textwidth}@{}}
    \toprule
    Backend & Authentic excerpt & Illustrative feature \\
    \midrule
    Claude Sonnet~4.6 (4.50) & ``The wooden table had absorbed thirty years of meals and knew, by grain alone, who was grieving.'' & Concrete phenomenal detail combined with object interiority. \\
    GPT-5.4-mini (4.20) & ``A pale nick on the board's rim shines like a tiny healed mouth, remembering the knife.'' & Compact visual grounding and defamiliarization. \\
    Gemma~4 E4B (3.90) & ``The light, strained through the venetian blinds, fell in dusty, rectilinear slats, each one a passage marking time's slow, reluctant crawl.'' & Coherent imagery from the smallest local backend despite its non-improvement in aggregate. \\
    \bottomrule
  \end{tabularx}
  \Description{Three illustrative D_full excerpts from Claude Sonnet 4.6, GPT-5.4-mini, and Gemma 4 E4B, with brief descriptions of their literary features.}
\end{table*}

This pattern provides preliminary evidence that staged defamiliarization can improve judged magical-realism quality in camera-conditioned everyday narration. It should not be read as evidence that monotony was reduced, that readers would find the outputs less boring, or that all models benefit equally. The smallest evaluated backend did not convert the added structure into higher judged magical-realism quality. One hypothesis consistent with this pattern is that a model must be able to follow several simultaneous constraints---visual grounding, motif continuity, voice consistency, and the current literary lens---for the added structure to produce higher-scoring outputs; a single-backend result is insufficient to distinguish this from alternative explanations (architecture, quantization, or a prompt-following characteristic of that specific model). Confirming or falsifying this capability hypothesis would require evaluation on additional small models. The positive result for both cloud-hosted and local/server-class backends does indicate that the benefit is not confined to a single provider or model family.

The evaluation also includes a workstation-based latency observation. On the commodity-GPU testbed, Gemma~4 E4B completed \regime{D\_full} in approximately 842~ms per tick, indicating a useful latency target for future device-level investigation. This is not evidence of on-device feasibility, battery adequacy, thermal acceptability, or AR-glasses deployment. It only shows that the control loop can execute within a sub-second per-tick budget on the evaluated workstation hardware for that backend.

Intermediate regimes and analyses of diversity, repeated templates, and editorial behavior are reserved for a full paper. The endpoint comparison is sufficient for the present bounded claim.

\section{Discussion and Limitations}

The result suggests a simple design interpretation, not a measured monotony outcome: staged defamiliarization can give an ambient narrator a second source of temporal variation. In everyday camera streams, the first source of variation is the world itself. People move, light changes, objects enter and leave frame, and the wearer shifts viewpoint. This visual variation may still be narratively shallow when the person remains in the same type of place or activity. The prompt schedule supplies another kind of movement by changing how the system is asked to interpret the same kind of scene.

This matters for camera-mediated everyday XR because many everyday experiences are not eventful in a conventional narrative sense. A useful ambient narrator may need to make repetition livable without fabricating dramatic events. The evaluated regime attempts this by shifting among deduction, estrangement, personification, and atmosphere while preserving session memory. The measured gains are consistent with the idea that interpretive variation can improve literary output under mundane visual input.

From a cognitive-poetic perspective, the rotating lenses may function as controlled foregrounding: departures from habitual description can make ordinary scenes more striking and affectively salient, but can also slow processing \citep{miall1994foregrounding}. Naturalistic reader-response work similarly connects textual features with comprehension, affect, and liking \citep{tilmatine2024affect}. For wearable narration, the desired outcome may therefore be sufficient estrangement to renew perception without overloading reading or attention.

The backend pattern also cautions against treating temporal prompting as model-independent. \regime{D\_full} asks a backend to ground in an image, remember a motif, maintain a voice, obey the current lens, respect pacing, and produce only a short sentence. Models with insufficient capability may experience this as overload rather than guidance, though a single negative case does not establish this as a general rule. The observation that Gemma~4 E4B did not improve under \regime{D\_full} therefore matters as a caveat: staged defamiliarization is not merely a prompt wrapper that automatically improves any vision-language model, and any claim of on-device viability requires evaluation on more small models before it can be defended.

Recent LLM research increasingly treats creative diversity as a planning problem rather than a sampling problem \citep{cao2026dpwriter}. This perspective is compatible with staged defamiliarization, which introduces divergence through a scheduled change of interpretive task. However, high-quality individual outputs can coexist with homogenization across generations, and common creativity metrics capture different, sometimes conflicting dimensions \citep{wenger2026homogeneous,lu2026rethinking}. The present Faris gains therefore do not establish that \regime{D\_full} produces greater within-session novelty or broader diversity across sessions.

At the same time, textual-output quality is not wearable experience, and genre quality is not monotony reduction. The Faris composite measures whether generated novellas display attributes of magical realism as judged by two frontier models. It does not measure whether output repetition decreases, whether interpretive novelty is sustained over time, whether a wearer would want to receive these narratives, whether the narration would be distracting, whether it would alter attention, or whether bystanders would find the system acceptable. LLM-as-judge scores are useful for early characterization, but they should not be confused with human ratings or field evidence.

Recent creative-writing benchmarks further caution that off-the-shelf LLM judges only partially align with human preferences and can be sensitive to prompt design and minor prompt variations \citep{fein2026litbench,lu2026rethinking}. Using two blinded judges reduces dependence on one model, but does not establish reader validity because both may share stylistic preferences. Future evaluation should combine repeated generations, human pairwise judgments, and separate measures of genre quality, novelty, coherence, and willingness to continue reading.

The study has several concrete limitations. It uses only eight short clips, all evaluated in English, and does not quantify how visually or semantically repetitive those clips are. Each backend--clip--condition cell was generated once, so the paired bootstrap captures variation across the selected clips but not stochastic variation across repeated model samples; future work should run multiple generations per cell or use hierarchical models with generations nested within clips. The study relies on two LLM judges rather than human readers or wearers. It uses prerecorded egocentric video rather than direct glasses deployment. It does not measure battery drain, thermal behavior, network fallback, device-level latency, display legibility, audio delivery, interruption costs, or social acceptability. The 842~ms latency result is a workstation proxy and should not be interpreted as deployment evidence. The paper also does not evaluate broader forms of everyday XR interaction beyond camera-conditioned literary narration.

Privacy and bystander consent are central to any future version of this system. Always-available cameras can capture sensitive places, unconsenting people, and private routines. Future everyday-XR prototypes should prioritize on-device processing where possible, clear capture indicators, user control over recording and narration, and mechanisms for suppressing capture or generation in sensitive contexts. These requirements sit outside the present computational characterization but are prerequisites for responsible deployment.

The next empirical step is therefore not simply to add more prompts or models. A future system could replace deterministic lens rotation with adaptive temporal control. Prediction error and prediction uncertainty offer principled signals for detecting event boundaries \citep{kumar2023surprise,nguyen2026segmentation}. Visual change, linguistic repetition, and user behavior are additional candidate signals to test as triggers for a lens transition when the current narrative frame ceases to explain the stream effectively. Evaluation should test whether textual improvements correspond to human judgments, including perceived event boundaries, novelty, comprehension, and distraction. Because the system is intended for wearable use, evaluation should also assess reading speed and display comfort \citep{kim2026readar}, rather than assuming that periodic stylistic change reduces habituation. This requires larger and more varied everyday corpora, direct device measurements, and human-experience studies that distinguish delight, distraction, fatigue, privacy concern, and willingness to keep using the system.

\section{Conclusion}

This paper asked whether \regime{D\_full} improves judged magical-realism quality over \regime{A\_flat} on short everyday egocentric streams. In a focused, paired complete-case endpoint comparison across eight clips and six vision-language backends, \sys{}'s full regime improved the two-judge mean Faris composite for five of six backends. The result suggests that changing the interpretive lens over time can improve camera-conditioned literary narration. The claim is deliberately bounded: this is preliminary computational evidence about generated text, not a direct evaluation of perceived monotony or validation of an everyday wearable experience. Direct AR-glasses deployment, device-level evaluation, monotony-specific metrics, privacy-sensitive system design, and human validation remain future work.

\begin{acks}
This work was supported in part by JSPS KAKENHI Grant Numbers
25KK0001 and 25K21241; JST Moonshot R\&D Grant JPMJMS2012; and the
Princeton University--The University of Tokyo Strategic Partnership
Seed Grant (Teaching and Research Collaboration, 2025--2026).

\end{acks}

\bibliographystyle{ACM-Reference-Format}
\bibliography{references.bib}

\end{document}